\documentclass[aps,prb,twocolumn,superscriptaddress,showpacs,amsmath,amssymb,longbibliography]{revtex4-2}
\usepackage[english]{babel}
\usepackage{amsmath}
\usepackage{bm}
\usepackage{graphicx,bbm} 
\usepackage[T1]{fontenc}
\usepackage{times}
\usepackage{epsfig} 
\usepackage{soul}
\usepackage[utf8]{inputenc}
\usepackage[colorlinks,linkcolor=blue,citecolor=blue,urlcolor=blue,breaklinks=true]{hyperref}
\usepackage{color}

\definecolor{nred} {RGB}{224,0,0}
\definecolor{nblue} {RGB}{28,130,185}
\definecolor{dgreen} {RGB}{78,138,21}
\definecolor{norange}{RGB}{230,120,20}

\begin{document} 
\title{Subdiffusion and density profiles in folded XXZ and $t$-$J_z$ models on a chain}
\author{S. Morys}
\affiliation{Department of Theoretical Physics, Faculty of Fundamental Problems of Technology, Wroc\l aw University of Science and Technology, 50-370 Wroc\l aw, Poland}
\author{J. Herbrych}
\affiliation{Department of Theoretical Physics, Faculty of Fundamental Problems of Technology, Wroc\l aw University of Science and Technology, 50-370 Wroc\l aw, Poland}
\author{M. Mierzejewski}
\affiliation{Department of Theoretical Physics, Faculty of Fundamental Problems of Technology, Wroc\l aw University of Science and Technology, 50-370 Wroc\l aw, Poland}
\author{P. Prelov\v{s}ek}
\affiliation{Jo\v zef Stefan Institute, SI-1000 Ljubljana, Slovenia}

\date{\today}
\begin{abstract}
Integrable models, such as the one-dimensional XXZ spin model and the $t$-model representing the fermionic Hubbard model in the $U \to \infty$ limit, in general exhibit anomalous (mostly ballistic) transport even at high temperatures. In a generic scenario, it is expected that the transport will be reduced from ballistic to diffusive when a finite integrability-breaking perturbation (IBP) is introduced. However, in some cases, the IBP can lead to a nonstandard diffusion. E.g., adding perturbation which retains the impenetrability of electrons in the $t$-model or preserves the number of the domain walls in the XXZ model in the easy-axis $\Delta > 1$ regime turns the transport into a subdiffusive one. We numerically investigate such a scenario within the folded ($\Delta \to \infty$) XXZ and $t$-$J_z$ models, calculating the evolution of the corresponding density profiles. We show that they reveal strong deviations from Gaussian profiles, expected for normal diffusion. In particular, in the perturbed folded model, the profile appears exponential which can be made compatible with subdiffusive dynamical spin conductivity. 
\end{abstract}

\maketitle

\section {Introduction} 

Integrable quantum many-body lattice models have been very active theoretical subject in last decades, in particular with respect to challenging questions of finite-temperature transport (see the overview \cite{bertini21}), with the most investigated case being the one-dimensional (1D) XXZ spin model but as well the 1D Hubbard model. The anomalous transport properties emerge from the link with the macroscopic number of conserved local~\cite{zotos97} and quasilocal~\cite{prosen11,prosen13} quantities, as captured within generalized hydrodynamics (GHD) \cite{ilievski17,bulchandani18,denardis18}. In general, quantities that overlap with conserved quantities would exhibit ballistic transport at $T>0$, as characterized, e.g., by finite charge/spin stiffness $D(T>0) >0$ \cite{castella95,zotos97}. A particular situation appears when the overlap of currents with conserved quantities vanishes in the macroscopic limit. This is the case in the XXZ spin chain in the easy-axis regime $\Delta > 1$ where numerical studies \cite{znidaric11,steinigeweg12,karrasch14} and GHD \cite{ilievski17,ilievski18,medenjak17,gopalakrishnan19} reveal spin diffusion being anomalous (e.g. dissipationless) in several respects \cite{prelovsek04,znidaric14,prelovsek22,pawlowski25}. Much less investigated is the case of the 1D fermionic Hubbard model, where in the limit of $U \to \infty$ \cite{ogata90,bertini17,tartaglia22} the analogous spin diffusion appears in the unpolarized spin system \cite{prelovsek04,feldmeier22,rekas26}.

Ballistic transport at $T>0$ is expected to reduce to normal (dissipative) diffusive transport when integrability-breaking perturbation (IBP) is introduced. On the other hand, the novel phenomenon of subdiffusion (SD) can result when IBP are applied to integrable (dissipationless) diffusive transport. Indications for such SD have been found in the folded XXZ model (the $\Delta\to\infty$ limit of the XXZ model) \cite{denardis22} and the $t$-$J_z$ chain (the $U\to\infty$ limit of the Hubbard model) \cite{rekas26}. In the latter model, the lack of spin diffusion can be traced back to the impenetrability of particles (also referred to as single-file or constrained systems) \cite{prelovsek04,feldmeier22,krajnik24,rekas26}, since the spin sequence (despite nontrivial charge dynamics) remains unchanged. The conservation of the particle sequence (in this case spin) is intimately related to the (strong) fragmentation of the Hilbert space elaborated extensively in connection with the dipole (and multipole) conserving systems \cite{sala20,khemani20,feldmeier20,feldmeier22,kohlert23,prelovsek24}. Similar arguments in terms of the noncrossing properties of domain walls (DW) have been presented for the folded XXZ model \cite{denardis22,pawlowski25}.

SD in 1D is characterized by the time evolution of the density spread as $\propto \tau^{-1/z}$ with $z > 2$. Consequently, the first goal of our present numerical study is to confirm clearly that the SD in the perturbed folded XXZ model belongs to the class with dynamical exponent $z=4$ \cite{denardis22} while this has been recently shown for the model \mbox{$t$-$J_z$} \cite{rekas26}. In both cases, the anomalous transport originates in the impenetrability (single-file/constrained) character of the spins \cite{feldmeier22,krajnik24,pawlowski25}. However, the question of the corresponding time evolution of spin density profiles, as defined by the correlation function $C(x=j-i,\tau)\propto \langle S^z_j(\tau) S^z_i(0) \rangle $ emerging from the initial $C(x,\tau=0) = \delta(x)$ is open. In normal diffusive systems with $z=2$ the Gaussian form is expected for $C(x,\tau)$, which we confirm also for integrable versions of both models. On the other hand, we present results that for perturbed models that preserve impenetrability (Hilbert-space fragmentation), the  $C(x,\tau)$ profiles are evidently not Gaussian, at least for larger IBP. In particular, for the perturbed folded model $C(x,\tau)$ appears to be a simple exponential. This unusual behavior can be made compatible with the dynamical spin conductivity of SD, $\sigma_s(\omega) \propto \omega^{1/2}$. It should be emphasized that SD is typically associated with Griffiths-like mechanisms induced by disorder \cite{gopalakrishnan16,luschen17} or Stark localization. In the latter, dipole conservation in the presence of external fields can suppress transport \cite{guardado20,kohlert23,prelovsek24}. In contrast, the emergence of SD in homogeneous quantum many-body lattice systems remains highly unusual and challenges conventional expectations for the transport in clean systems.

\section{Folded XXZ model}
\label{sec:folded}

The folded XXZ model emerges from the 1D anisotropic spin $S=1/2$ chain,
\begin{equation} 
\widetilde H_{XXZ} = J \sum_i [\frac{1}{2} (S^+_{i+1} S^-_i + \mathrm{H.c.} ~)
+ \Delta S^z_{i+1} S^z_i ], \label{xxz}
\end{equation}
in the limit of $\Delta \to \infty$ where it reduces to the constrained model,
\begin{eqnarray}
\label{fold}
H_f &=& \frac{J}{2} \sum_i P_i (S^+_{i+1} S^-_i + \mathrm{H.c.} ~),\\
P_{i} &=& (S^z_{i+2}+ S^z_{i-1})^2 = \frac{1}{2} + 2 S^z_{i+2} S^z_{i-1}\,.\nonumber
\end{eqnarray}
Here, $P_{i}$ projectors allow for spin exchange only in sectors that conserve the number of domain walls (DW) \mbox{$N_{DW} = L - 4 \sum_i S^z_{i+1} S^z_i$}, while at the same time conserving the total spin $S^z_{\mathrm{tot}} = \sum_i S^z_i$. Importantly, the integrability of the folded model \cite{zadnik21,zadnik21a} can be broken with IBP in such a way that the spin sequence (impenetrability) and consequently the strong Hilbert-space fragmentation are preserved. In the following, we will assume $J=1$ as the unit of energy and as the IBP we consider the next-nearest-neighbor interaction term \mbox{$H' = J_2 \sum_i S^z_{i}S^z_{i+2}$}. 

\subsection{Spin diffusion}

In order to investigate the diffusive and SD transport, we focus on the spin current defined as
\begin{equation}
j_s= i\frac{J}{2} \sum_i P_i ( S^+_{i+1} S^-_i - \mathrm{H.c.} )~.\label{scurr}
\end{equation}
In the zero magnetization sector, $S^z_{\mathrm{tot}}=0$, normal diffusion is not  expected since all diagonal spin current elements vanish, i.e. $\langle n |j_s| n \rangle=0$ (here $|n\rangle$ are eigenvectors). This has been explicitly shown employing the Thouless approach (sensitivity of eigenstates to the magnetic flux \cite{edwards72}) for $N_{DW}=2$ and was otherwise tested numerically \cite{pawlowski25}. However, within the grandcanonical (GC) ensemble (averaging over $S^z_{\mathrm{tot}} \neq 0$ sectors), finite diffusive transport is still possible at $L \to \infty$.

Since the energy current \cite{zadnik21a} is not conserved within the folded model \eqref{fold} the relevant conserved quantity which has the overlap with $j_s$ is given by
\begin{equation}
j_{DW}= i\frac{J}{2} \sum_i (S^z_{i+2}+ S^z_{i-1}) ( S^+_{i+1} S^-_i - \mathrm{H.c.} ), \label{dwc}
\end{equation} 
representing the DW current emerging from the conserved $N_{DW}$. It was shown \cite{zadnik21} that Eq.~\eqref{dwc} is the dominant component of the energy current  in the original XXZ model \eqref{xxz} in the large anisotropy limit $\Delta \gg 1$. It is evident that within the $S^z_{\mathrm{tot}}=0$ subsector the overlap vanishes, $\langle j_s\, j_{DW} \rangle = 0$, while within the GC average in general $|\langle j_s\, j_{DW} \rangle|^2 > 0$, allowing for finite dc transport \cite{zotos97}, analogous to the general XXZ model at finite $\Delta >1$.

Dynamical spin diffusion can be evaluated within the linear-response theory at $T \to \infty$ as
\begin{equation}
{\cal D}_s(\omega) = \frac{1}{L \widetilde \chi_0} \int_0^\infty d \tau \mathrm{e}^{i \omega \tau} \langle j_s( \tau) j_s \rangle,
\quad \widetilde \chi_0 =\frac{1}{4}, \label{diff}
\end{equation}
where $\widetilde \chi_0 = T \chi_0$ is the static (renormalized) spin susceptibility. In the following, we present the results for ${\cal D}_s(\omega)$, obtained numerically using the microcanonical Lanczos method (MCLM) \cite{long03,prelovsek13,prelovsek21}. Within the folded model, such an approach allows the calculation of system sizes up to $L =32$ sites [with periodic boundary conditions (PBC)] and the frequency-resolution $\delta \omega \simeq 10^{-3}$.

\begin{figure}[tb]
\includegraphics[width=1.0\columnwidth]{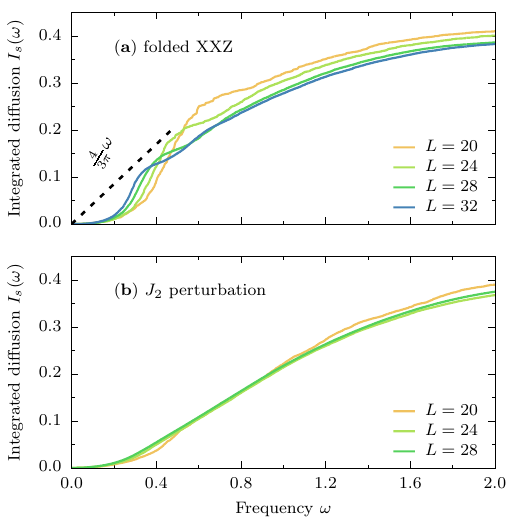}
\caption{Integrated dynamical spin diffusion $I_s(\omega)$ as calculated via MCLM for different chains with $ L = 20 - 32$ sites within the $S^z_\mathrm{tot}=0$ sector for (a) the integrable folded model [the dashed line represents the GHD result, $I_s(\omega \sim 0) \sim 4/(3\pi)\,\omega$~\cite{gopalakrishnan19}, and (b) the perturbed model with $J_2=J$.} 
\label{fig1}
\end{figure}

It should be pointed out that there is a clear difference of ${\cal D}_s(\omega)$ between an integrable and a perturbed folded model even when Eq.~(\ref{diff}) is evaluated in the subsector $S^z_{\mathrm{tot}}=0$ and with PBC. In Fig.~\ref{fig1} we show the integrated dynamical diffusion, $I_s(\omega) = \int_0^\omega d \omega' {\cal D}_s(\omega')$. The integrable model, see Fig.~\ref{fig1}(a), reveals an anomalous ${\cal D}_s(\omega)$ with a vanishing dc value ${\cal D}_s^0 = {\cal D}_s(\omega =0)=0$ consistent with $\langle j_s j_{DW} \rangle = 0$. However, one can observe very large finite-size oscillations on the $\omega/L$ scale \cite{prelovsek04}, which in the limit $L \to \infty$ converge to (anomalous) diffusion with a finite dc value consistent with ${\cal D}_s^0 = 4/(3\pi) $, as evaluated within GHD \cite{gopalakrishnan19}. On the other hand, within the perturbed model with $J_2=J$ presented in Fig.~\ref{fig1}(b), the $I_s(\omega)$ curves with increasing $L$ remain consistent with SD and ${\cal D}_s^0 = 0$.

\subsection{Spin density profiles} 
 
Spin transport at high $T$ can be tested via the density profile, as defined by the spin density correlations,
\begin{equation}
C(x,\tau) = 4 \langle S^z_{i+x}(\tau) S^z_i(0) \rangle, ~\label{cxt}
\end{equation}
emerging from the initial condition, $C(x,0)= \delta(x)$. We evaluate $C(x,\tau)$ numerically using two procedures. Within the Lanczos-propagation approach on a chain with PBC (with up to $L =30$ sites with $N_{st} \sim 10^7$ basis states) we start with a few $N_s$ randomly chosen wave-functions within the GC ensemble $|\Psi_0 \rangle$. Such state represents a mixture of all $N_{DW}$ and all $S^z_{\mathrm{tot}}$ sectors. Next, the time evolution $|\widetilde \Psi(\tau)\rangle = \mathrm{exp}(-iH \tau)~S^z_i |\Psi_0 \rangle$ is followed numerically to evaluate $C(x,\tau)$ for all $|x| \leq L/2$. This procedure (even with modest sampling $N_s \sim 4$ but in large Hilbert space $N_{st}$) satisfies the proper initial condition, i.e., $C(x,\tau =0) = \delta(x)$. 

It should be noted that $C(x,\tau)$ obtained with the help of Lanczos propagation can capture correct (macroscopic) times only up to $\tau< \tau^* \propto L$, i.e., before the profiles reach the boundaries, open or periodic. Therefore, it is desirable to consider systems with as large $L$ as possible. To this end, we employ the matrix-product-state (MPS) framework, implementing time evolution using the time-evolving block decimation (TEBD) algorithm. The disadvantage is that the straightforward MPS method favors initial states that are simple products of local spin states, i.e., $|\Psi_0 \rangle$ are already in definite subspaces of $S^z_{\mathrm{tot}}$ and also $N_{DW}$. In the following, we will consider the open boundary system of $L=70$ sites in the $S^z_{\mathrm{tot}}=0$ sector and average over $N_s \sim 100$ initial product states.

\begin{figure}[tb]
\includegraphics[width=1.0\columnwidth]{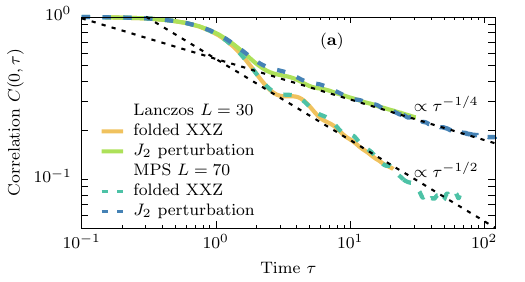}
\caption{ Local spin correlation $C(0,\tau)$ (in log-log scale) as calculated for the basic and perturbed $J_2 = J$ folded model, via the Lanczos-evolution approach (full line; $L=30$) and MPS method (dashed line; $L=70$). Black dashed lines represent fit to the $z=2$ and $z=4$ scaling.} 
\label{fig2}
\end{figure}

Let us first focus on the local auto-correlation function $C(0,\tau)$, which already determines the transport character through the scaling $C(0,\tau) \propto \tau^{-1/z}$. In Fig.~\ref{fig2} we present the Lanczos results (for $L=30$) as well as the MPS result (for $L = 70$) for two different cases. The unperturbed folded model, Eq.~\eqref{fold}, follows the scenario with (dissipationless) $z=2$ diffusion, as expected. On the other hand, the perturbed case (with chosen $J_2 = J$ being quite large, i.e., the potential and exchange energy being of similar order to minimize the transient regime) is quite evidently SD with $z = 4$ scaling \cite{denardis22,krajnik24,rekas26}. 

\begin{figure}[tb]
\includegraphics[width=1.0\columnwidth]{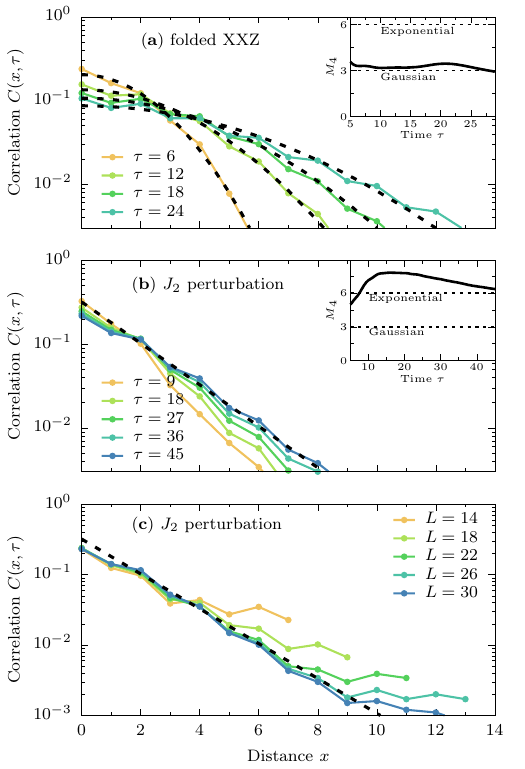}
\caption{Spin correlation profile $C(x,\tau)$ for the folded model at various times $\tau$ as calculated via Lanczos-propagation procedure. Panel~(a) depicts results for integrable model on $L=30$ sites for $\tau \leq 24$. Dashed lines represent fits to the Gaussian profiles. (b) depicts results for the perturbed model with $J_2= J$ with $\tau \leq 45$. Dashed lines represent fit to the exponential profile. Insets in both panels show corresponding kurtosis $M_4(\tau)$. Panel (c) depicts profiles for perturbed case as (b) but for fixed $\tau=36$ at increasingly long chains $L = 14 - 30$.} 
\label{fig3}
\end{figure}

In Fig.~\ref{fig3}(a) we show $C(x,\tau)$ profiles for the integrable folded model obtained via the Lanczos method for the $L=30$ system and $\tau < \tau^* < 45$. There are visible \textbf{}even/odd-site oscillations, which are a specific property of the folded model, where the exchange term leads to the hopping of DW by two sites \cite{denardis22,pawlowski25}. Nevertheless, for intermediate $\tau$ the profile can be well captured with the Gaussian $C(x,\tau) \propto \tau^{-1/2}\mathrm{exp}[- x^2/(4 {\cal D} \tau)]$, where the diffusion constant ${\cal D} \sim 0.4$ is close to the value within the GHD theory ${\cal D} = 4/(3\pi)$ \cite{ilievski17}.

On the other hand, within the perturbed model with chosen $J_2=J$, as shown in Fig.~\ref{fig3}(b), the evolution appears much slower and at intermediate $\tau$ the profiles are described well via a simple exponential 
\begin{equation}
C(x,\tau) \propto \tau^{-1/4}\mathrm{exp}(- a |x|/\tau^{1/4} )\; , \label{proft}
\end{equation}
again with quite pronounced even/odd-site oscillations. Such profile remains valid up to $\tau\sim 45$, above which the finite-size effects start to influence the result. As confirmation, Fig.~\ref{fig3}(c) shows that the exponential dependence given by Eq.~\eqref{proft} becomes increasingly valid as the system size, $L$, increases. Consequently, this exponential profile does not seem to be a finite-size effect.

A less stringent test can be obtained by following kurtosis $M_4 = \langle x^4 \rangle / \langle x^2 \rangle ^2$, shown in the insets of Figs.~\ref{fig3}(a),(b), where $\langle x^\alpha \rangle \equiv \sum_x x^\alpha C(x,\tau)$. Our results indicate that the integrable case $M_4(\tau) \sim 3$ is consistent with the Gaussian profile, while the perturbed model (with $J_2 = J$) is close to the value expected for the exponential profile, $M_4(\tau) \sim 6$.

\begin{figure}[tb]
\includegraphics[width=1.0\columnwidth]{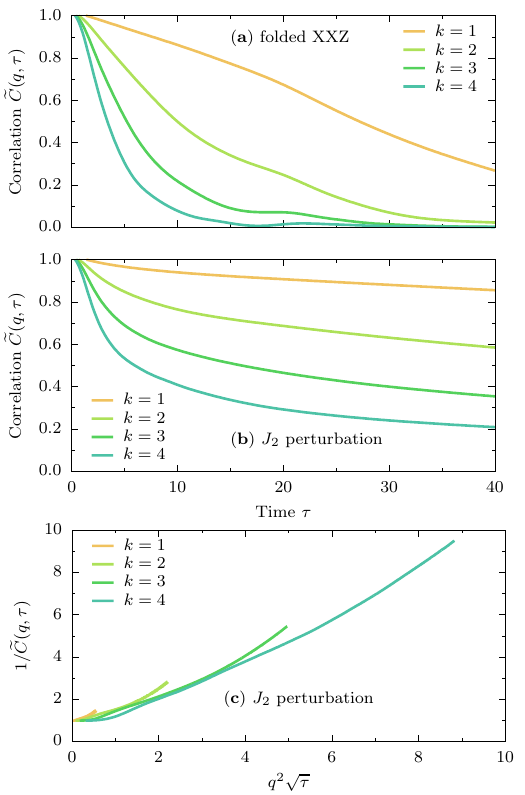}
\caption{Dynamical structure function $\widetilde C(q,\tau)$, as calculated with Lanczos-evolution procedure for $L=28$ chain with PBC for different wave-vectors $q= (2 \pi/L) k$ with $k=1 - 4$ for (a) the integrable folded model, (b) for the perturbed model with $J_2=J$, and (c) again for $J_2=J$ but for $1/\widetilde C(q,\tau)$ vs. scaling variable $q^2 \sqrt{\tau}$.}
\label{fig4}
\end{figure}

We are unaware of other examples for such a strong deviation from the standard Gaussian profiles, even being non-analytical at $x=0$. We note that analogous observation follows from the dynamical structure function $\widetilde C(q,\tau)= \langle S^z_{-q}(\tau) S^z_q(0) \rangle$ where $S^z_q= \sum_i \mathrm{exp}(iqx_i) S^z_i$ and \mbox{$q = 2\pi k/L$} on a chain with PBC. In analogy to Eq.~\eqref{cxt}, the evolution $\widetilde C(q,\tau)$ can be calculated directly via the Lanczos time evolution and the results for the lowest $k=1 - 4$ are presented in Fig.~\ref{fig4}. Although for integrable folded model [Fig.~\ref{fig4}(a)] the decay is (approximately) exponential $\widetilde C(q,\tau) \sim \mathrm{exp}(- {\cal D} q^2 \tau)$, this is not the case within the perturbed model in Fig.~\ref{fig4}(b). Here, for longer $\tau$ and for intermediate $q$ with $2 < k < L/4$, the decay resembles a power law emerging from the Fourier transform of Eq.~\eqref{proft}, i.e., 
\begin{equation}
\widetilde C(q, \tau) \propto a/( a^2+  q^2 \sqrt{\tau})\;.\label{profq}
\end{equation} 
Fig.~\ref{fig4}(c) shows $\widetilde C(q, \tau)^{-1}$ versus $q^2 \sqrt{\tau}$, demonstrating that the numerical results obtained in the momentum space are indeed consistent with Eq.~\eqref{profq} in terms of time and momentum-dependence. 

An argument for such an anomalous decay can be given in terms of the memory-function formalism and hydrodynamics \cite{mori65,forster75,prelovsek24}, where generally (at $q \ll \pi$) in a system with conserved $S^z_{\mathrm{tot}}$ one can write 
\begin{equation}
\widetilde C(q,\omega) = - \mathrm{Im} ~\chi_q /[ \omega + q^2 N(q,\omega)]~. \label{mf}
\end{equation}
At least for $q \to 0$ one could expect spin susceptibility $\chi_q \sim \chi_0$ and, more relevant here, the relation to dynamical spin conductivity $\mathrm{Im}\,N(q,\omega) = {\cal D}_s(\omega) = \sigma_s(\omega)/\chi_0 $. Assuming SD behavior $\sigma_s(\omega) \propto \omega^{1/2}$ \cite{denardis22,krajnik24} would imply that the correlation function [following Eq.~\eqref{mf}] in regime $\omega \to 0$ would be of the form $\widetilde C(q,\omega) \propto 1/(q^2\sqrt{\omega})$. The latter is exactly the Fourier transform of Eq.~\eqref{profq} for $\tau \to \infty$. Note that such a scenario is not the only possibility following from generic Eq.~\eqref{mf}, since it requires further nontrivial assumptions, e.g., that $N(q,\omega)$ is $q$-independent or at least analytical function of $q$ at $q \to 0$,

\section{$t$-$J_z$ model}

Compared to the folded XXZ model, the generalized $t$-model is conceptually simpler, representing the limit of the Hubbard model for $U \to \infty$. Note that the latter is close to the physics of cuprates \cite{dagotto94} and fermionic cold-atom systems \cite{bordia16}. To study the phenomenon of SD, we consider the $t$-$J_z$ model which also includes anisotropic exchange, 
\begin{equation}
H_t = - t \sum_{i,s = \uparrow,\downarrow} (\widetilde c^\dagger_{i+1,s} \widetilde c_{i,s} + 
\mathrm{H.c} ) + J_z \sum_i S^z_i S^z_{i+1}, \label{tjz}
\end{equation}
where double occupation of sites is not allowed, and consequently we are dealing with projected fermionic operators $ \widetilde c_{i,s} = {\cal P}_i c_{i,s} {\cal P}_i$ with $ {\cal P}_i = 1-n_{i \uparrow} n_{i\downarrow}$, and $S^z_i =\frac{1} {2}(n_{i\uparrow} - n_{i,\downarrow})$. The corresponding charge and spin currents are given by
\begin{equation}
j_{c,s} = a_{c,s} \sum_{i,s} f^{c,s}_s ( i \widetilde c^\dagger_{i+1,s} \widetilde c_{i,s} + \mathrm{H.c.} ), \label{jcs}
\end{equation}
where $a_c=t, a_s=t/2$, and $f^c_s = f^s_\uparrow = - f^s_\downarrow =1$.

Similarly to the 1D finite-$U$ Hubbard model \cite{lieb68,ilievski17}, the pure $t$-model (at $J_z=0$) is integrable. However, the latter is much simpler \cite{ogata90}, since its eigenstates can be mapped to free fermions on a chain. The $t$-model is an example of impenetrability within which the spin sequence (attached to fermions) is preserved (also referred to as single-file or constrained systems \cite{krajnik24}), resulting in strong Hilbert-space fragmentation. Still, the spin dynamics is nontrivial. In particular~\cite{prelovsek04,gamayun23}, away from half-filling $N_f = N_\downarrow + N_\uparrow \ne L$, it reveals integrable (dissipationless) diffusion at finite-$T$ even in a spin-unpolarized system $S^z_{\mathrm{tot}}=0$. Introducing IBP with anisotropic interaction $J_z \ne 0$ reduces charge transport to a diffusive one, but still preserves spin sequences and Hilbert-space fragmentation. 

\begin{figure}[tb]
\includegraphics[width=1.0\columnwidth]{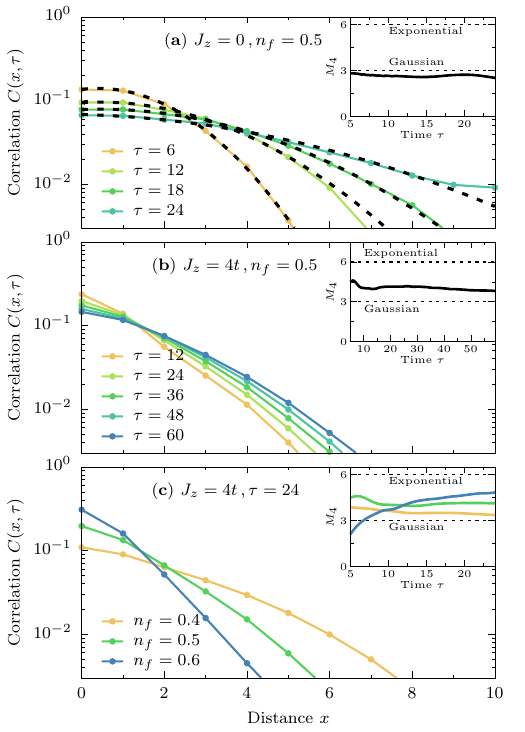}
\caption{ Spin correlation profile $C(x,\tau)$ within  the $t$-$J_z$ model on a chain with $L = 20$ sites,  (a) at quarter-filling, $n_f = N_f/L = 0.5$ for the integrable $t$-model for various times $\tau \leq 24$, (b) again for $n_f = 0.5$ but within perturbed model with  $J_z= 4t$ for $\tau \leq 60$, and (c) for fixed $J_z= 4t$ and  $\tau = 24$ for different fillings
$n_f= 0.4 - 0.6$, with corresponding $M_4(\tau)$ in the insets.} 
\label{fig5}
\end{figure}

The transport properties of the $t$-$J_z$ model  \cite{rekas26} are quite analogous to the folded model as described in Sec.~\ref{sec:folded}. Within the integrable $t$-model the charge current $j_c$ is a conserved quantity, and the overlap of $j_s$ with $j_c$ is relevant for spin transport. Within the $S^z_{\mathrm{tot}}=0$ sector the overlap vanishes, i.e., $\langle j_s\,j_c \rangle =0$ \cite{rekas26}, resulting in dissipationless diffusion within the GC ensemble (or at $L \to \infty$) \cite{prelovsek04,krajnik24}. Finite IBP turns charge transport to diffusive in and spin transport at $S^z_{\mathrm{tot}}=0$ to SD. It has been numerically confirmed \cite{rekas26} that the latter also belongs to $z=4$ universality (at least for large IBP as  $J_z=4t$ considered here), i.e., to anomalous spread $\langle x^2 \rangle \propto \tau^{1/2}$, consistent with single-file systems \cite{krajnik24}. 

Less investigated are the corresponding correlation functions $C(x,\tau)$. In Figs.~\ref{fig5}(a),(b) we present numerical results for $C(x,\tau)$, as obtained via Lanczos evolution on chains with $L = 20$ sites in the quarter-filling, i.e., in the $n_f= N_f/L =0.5$ sector. Although reachable systems are smaller relative to the folded model, the advantage is the absence of even/odd-site effects. In Fig.~\ref{fig5}(a) we confirm that $C(x,\tau)$ profiles can be described by the Gaussian function and kurtosis $M_4(\tau) \sim 3$, at least up to $\tau \sim 20$. On the other hand, within the perturbed $t$-$J_z$ model with chosen $J_z=4t$ the envelope is not Gaussian since $M_4(\tau) \gtrsim 3$, but also not a simple exponential. Still, the profile does not appear as universal as in the case of the perturbed folded model in Sec.~II, since it also depends on the filling as presented in Fig.~5(c). It appears that the deviation from the Gaussian profile increases with $n_f$, at least up to the presented $n_f = 0.6$. We note that the latter case is also close to the maximum size of the Hilbert subspace in a given model.

\section{Conclusions}

Considered models, the 1D folded XXZ model and the 1D $t$-$J_z$ model belong to the class of impenetrable particles, i.e., despite nontrivial spin dynamics, the DW sequence and spin sequence are preserved, respectively. This leads to the observed nonstandard spin transport at $S^z_{\mathrm{tot}}=0$, both in the pure models which exhibit the dissipationless (integrable) spin diffusion and the subdiffusion within $z=4$ class when one introduces IBP, provided that the latter preserves the Hilbert-space fragmentation (impenetrability). It should be stressed that any IBP that would allow for the exchange of spins (and mixing of spin sequences) is expected to eventually induce normal spin diffusion. 

For integrable models, as expected, the spin-profile evolutions tested numerically $C(x,\tau)$ are well consistent with the Gaussian profiles. However, results obtained for perturbed models reveal a clear deviation from the Gaussian universality. In particular, the perturbed folded model reveals a strong deviation with a profile function being a simple exponential for large enough IBP and intermediate times $\tau < \tau^*(L)$, i.e., before finite-size effects become relevant. For the perturbed $t-J_z$ model (away from half-filling, $n_f \neq 1$)  the profile is not the same, but evidently non-Gaussian for all considered fillings, although still dependent on the latter. Thus, the actual profiles, all belonging to the SD $z=4$ class, are still dependent on the model. Although we can connect the exponential profile (via the memory-function formalism) in the case of a perturbed folded model to the SD dynamical spin conductivity $\sigma_s(\omega) \propto \omega^{1/2}$, this relation evidently involves further assumptions, which require a deeper understanding.
 
\begin{acknowledgments}
P.P thanks {\v Z}. Krajnik and L. Zadnik for fruitful discussions. P.~P. acknowledges the support by the program P1-0044 of the Slovenian Research and Innovation Agency (ARIS). M.~M. acknowledge support from the National Science Centre (NCN), Poland via project 2025/59/B/ST3/00029. Part of the calculations have been carried out using resources provided by the Wroclaw Centre for Networking and Supercomputing (\url{http://wcss.pl}).
\end{acknowledgments}

\bibliography{manufold}

\begin{thebibliography}{45}%
\makeatletter
\providecommand \@ifxundefined [1]{%
 \@ifx{#1\undefined}
}%
\providecommand \@ifnum [1]{%
 \ifnum #1\expandafter \@firstoftwo
 \else \expandafter \@secondoftwo
 \fi
}%
\providecommand \@ifx [1]{%
 \ifx #1\expandafter \@firstoftwo
 \else \expandafter \@secondoftwo
 \fi
}%
\providecommand \natexlab [1]{#1}%
\providecommand \enquote  [1]{``#1''}%
\providecommand \bibnamefont  [1]{#1}%
\providecommand \bibfnamefont [1]{#1}%
\providecommand \citenamefont [1]{#1}%
\providecommand \href@noop [0]{\@secondoftwo}%
\providecommand \href [0]{\begingroup \@sanitize@url \@href}%
\providecommand \@href[1]{\@@startlink{#1}\@@href}%
\providecommand \@@href[1]{\endgroup#1\@@endlink}%
\providecommand \@sanitize@url [0]{\catcode `\\12\catcode `\$12\catcode
  `\&12\catcode `\#12\catcode `\^12\catcode `\_12\catcode `\%12\relax}%
\providecommand \@@startlink[1]{}%
\providecommand \@@endlink[0]{}%
\providecommand \url  [0]{\begingroup\@sanitize@url \@url }%
\providecommand \@url [1]{\endgroup\@href {#1}{\urlprefix }}%
\providecommand \urlprefix  [0]{URL }%
\providecommand \Eprint [0]{\href }%
\providecommand \doibase [0]{https://doi.org/}%
\providecommand \selectlanguage [0]{\@gobble}%
\providecommand \bibinfo  [0]{\@secondoftwo}%
\providecommand \bibfield  [0]{\@secondoftwo}%
\providecommand \translation [1]{[#1]}%
\providecommand \BibitemOpen [0]{}%
\providecommand \bibitemStop [0]{}%
\providecommand \bibitemNoStop [0]{.\EOS\space}%
\providecommand \EOS [0]{\spacefactor3000\relax}%
\providecommand \BibitemShut  [1]{\csname bibitem#1\endcsname}%
\let\auto@bib@innerbib\@empty
\bibitem [{\citenamefont {Bertini}\ \emph {et~al.}(2021)\citenamefont
  {Bertini}, \citenamefont {Heidrich-Meisner}, \citenamefont {Karrasch},
  \citenamefont {Prosen}, \citenamefont {Steinigeweg},\ and\ \citenamefont
  {{\v{Z}}nidari{\v{c}}}}]{bertini21}%
  \BibitemOpen
  \bibfield  {author} {\bibinfo {author} {\bibfnamefont {B.}~\bibnamefont
  {Bertini}}, \bibinfo {author} {\bibfnamefont {F.}~\bibnamefont
  {Heidrich-Meisner}}, \bibinfo {author} {\bibfnamefont {C.}~\bibnamefont
  {Karrasch}}, \bibinfo {author} {\bibfnamefont {T.}~\bibnamefont {Prosen}},
  \bibinfo {author} {\bibfnamefont {R.}~\bibnamefont {Steinigeweg}},\ and\
  \bibinfo {author} {\bibfnamefont {M.}~\bibnamefont {{\v{Z}}nidari{\v{c}}}},\
  }\bibfield  {title} {\bibinfo {title} {{Finite-temperature transport in
  one-dimensional quantum lattice models}},\ }\href
  {https://doi.org/10.1103/RevModPhys.93.025003} {\bibfield  {journal}
  {\bibinfo  {journal} {Rev. Mod. Phys.}\ }\textbf {\bibinfo {volume} {93}},\
  \bibinfo {pages} {025003} (\bibinfo {year} {2021})}\BibitemShut {NoStop}%
\bibitem [{\citenamefont {Zotos}\ \emph {et~al.}(1997)\citenamefont {Zotos},
  \citenamefont {Naef},\ and\ \citenamefont {Prelov\v{s}ek}}]{zotos97}%
  \BibitemOpen
  \bibfield  {author} {\bibinfo {author} {\bibfnamefont {X.}~\bibnamefont
  {Zotos}}, \bibinfo {author} {\bibfnamefont {F.}~\bibnamefont {Naef}},\ and\
  \bibinfo {author} {\bibfnamefont {P.}~\bibnamefont {Prelov\v{s}ek}},\
  }\bibfield  {title} {\bibinfo {title} {{Transport and conservation laws}},\
  }\href {https://doi.org/10.1103/PhysRevB.55.11029} {\bibfield  {journal}
  {\bibinfo  {journal} {Phys. Rev. B}\ }\textbf {\bibinfo {volume} {55}},\
  \bibinfo {pages} {11029} (\bibinfo {year} {1997})}\BibitemShut {NoStop}%
\bibitem [{\citenamefont {Prosen}(2011)}]{prosen11}%
  \BibitemOpen
  \bibfield  {author} {\bibinfo {author} {\bibfnamefont {T.}~\bibnamefont
  {Prosen}},\ }\bibfield  {title} {\bibinfo {title} {{Open $\mathrm{XXZ}$ Spin
  Chain: Nonequilibrium Steady State and a Strict Bound on Ballistic
  Transport}},\ }\href {https://doi.org/10.1103/PhysRevLett.106.217206}
  {\bibfield  {journal} {\bibinfo  {journal} {Phys. Rev. Lett.}\ }\textbf
  {\bibinfo {volume} {106}},\ \bibinfo {pages} {217206} (\bibinfo {year}
  {2011})}\BibitemShut {NoStop}%
\bibitem [{\citenamefont {Prosen}\ and\ \citenamefont
  {Ilievski}(2013)}]{prosen13}%
  \BibitemOpen
  \bibfield  {author} {\bibinfo {author} {\bibfnamefont {T.}~\bibnamefont
  {Prosen}}\ and\ \bibinfo {author} {\bibfnamefont {E.}~\bibnamefont
  {Ilievski}},\ }\bibfield  {title} {\bibinfo {title} {{Families of Quasilocal
  Conservation Laws and Quantum Spin Transport}},\ }\href
  {https://doi.org/10.1103/PhysRevLett.111.057203} {\bibfield  {journal}
  {\bibinfo  {journal} {Phys. Rev. Lett.}\ }\textbf {\bibinfo {volume} {111}},\
  \bibinfo {pages} {057203} (\bibinfo {year} {2013})}\BibitemShut {NoStop}%
\bibitem [{\citenamefont {Ilievski}\ and\ \citenamefont
  {De~Nardis}(2017)}]{ilievski17}%
  \BibitemOpen
  \bibfield  {author} {\bibinfo {author} {\bibfnamefont {E.}~\bibnamefont
  {Ilievski}}\ and\ \bibinfo {author} {\bibfnamefont {J.}~\bibnamefont
  {De~Nardis}},\ }\bibfield  {title} {\bibinfo {title} {{Ballistic transport in
  the one-dimensional {H}ubbard model: The hydrodynamic approach}},\ }\href
  {https://doi.org/10.1103/PhysRevB.96.081118} {\bibfield  {journal} {\bibinfo
  {journal} {Phys. Rev. B}\ }\textbf {\bibinfo {volume} {96}},\ \bibinfo
  {pages} {081118} (\bibinfo {year} {2017})}\BibitemShut {NoStop}%
\bibitem [{\citenamefont {Bulchandani}\ \emph {et~al.}(2018)\citenamefont
  {Bulchandani}, \citenamefont {Vasseur}, \citenamefont {Karrasch},\ and\
  \citenamefont {Moore}}]{bulchandani18}%
  \BibitemOpen
  \bibfield  {author} {\bibinfo {author} {\bibfnamefont {V.~B.}\ \bibnamefont
  {Bulchandani}}, \bibinfo {author} {\bibfnamefont {R.}~\bibnamefont
  {Vasseur}}, \bibinfo {author} {\bibfnamefont {C.}~\bibnamefont {Karrasch}},\
  and\ \bibinfo {author} {\bibfnamefont {J.~E.}\ \bibnamefont {Moore}},\
  }\bibfield  {title} {\bibinfo {title} {{Bethe-Boltzmann hydrodynamics and
  spin transport in the XXZ chain}},\ }\href
  {https://doi.org/10.1103/PhysRevB.97.045407} {\bibfield  {journal} {\bibinfo
  {journal} {Phys. Rev. B}\ }\textbf {\bibinfo {volume} {97}},\ \bibinfo
  {pages} {045407} (\bibinfo {year} {2018})}\BibitemShut {NoStop}%
\bibitem [{\citenamefont {De~Nardis}\ \emph {et~al.}(2018)\citenamefont
  {De~Nardis}, \citenamefont {Bernard},\ and\ \citenamefont
  {Doyon}}]{denardis18}%
  \BibitemOpen
  \bibfield  {author} {\bibinfo {author} {\bibfnamefont {J.}~\bibnamefont
  {De~Nardis}}, \bibinfo {author} {\bibfnamefont {D.}~\bibnamefont {Bernard}},\
  and\ \bibinfo {author} {\bibfnamefont {B.}~\bibnamefont {Doyon}},\ }\bibfield
   {title} {\bibinfo {title} {{Hydrodynamic Diffusion in Integrable Systems}},\
  }\href {https://doi.org/10.1103/PhysRevLett.121.160603} {\bibfield  {journal}
  {\bibinfo  {journal} {Phys. Rev. Lett.}\ }\textbf {\bibinfo {volume} {121}},\
  \bibinfo {pages} {160603} (\bibinfo {year} {2018})}\BibitemShut {NoStop}%
\bibitem [{\citenamefont {Castella}\ \emph {et~al.}(1995)\citenamefont
  {Castella}, \citenamefont {Zotos},\ and\ \citenamefont
  {Prelov{\v{s}}ek}}]{castella95}%
  \BibitemOpen
  \bibfield  {author} {\bibinfo {author} {\bibfnamefont {H.}~\bibnamefont
  {Castella}}, \bibinfo {author} {\bibfnamefont {X.}~\bibnamefont {Zotos}},\
  and\ \bibinfo {author} {\bibfnamefont {P.}~\bibnamefont {Prelov{\v{s}}ek}},\
  }\bibfield  {title} {\bibinfo {title} {{Integrability and ideal conductance
  at finite temperatures}},\ }\href
  {https://doi.org/10.1103/PhysRevLett.74.972} {\bibfield  {journal} {\bibinfo
  {journal} {Phys. Rev. Lett.}\ }\textbf {\bibinfo {volume} {74}},\ \bibinfo
  {pages} {972} (\bibinfo {year} {1995})}\BibitemShut {NoStop}%
\bibitem [{\citenamefont {{\v{Z}}nidari{\v{c}}}(2011)}]{znidaric11}%
  \BibitemOpen
  \bibfield  {author} {\bibinfo {author} {\bibfnamefont {M.}~\bibnamefont
  {{\v{Z}}nidari{\v{c}}}},\ }\bibfield  {title} {\bibinfo {title} {{Spin
  transport in a one-dimensional anisotropic Heisenberg model}},\ }\href
  {https://doi.org/10.1103/PhysRevLett.106.220601} {\bibfield  {journal}
  {\bibinfo  {journal} {Phys. Rev. Lett.}\ }\textbf {\bibinfo {volume} {106}},\
  \bibinfo {pages} {220601} (\bibinfo {year} {2011})}\BibitemShut {NoStop}%
\bibitem [{\citenamefont {Steinigeweg}\ \emph {et~al.}(2012)\citenamefont
  {Steinigeweg}, \citenamefont {Herbrych}, \citenamefont {Prelov\v{s}ek},\ and\
  \citenamefont {Mierzejewski}}]{steinigeweg12}%
  \BibitemOpen
  \bibfield  {author} {\bibinfo {author} {\bibfnamefont {R.}~\bibnamefont
  {Steinigeweg}}, \bibinfo {author} {\bibfnamefont {J.}~\bibnamefont
  {Herbrych}}, \bibinfo {author} {\bibfnamefont {P.}~\bibnamefont
  {Prelov\v{s}ek}},\ and\ \bibinfo {author} {\bibfnamefont {M.}~\bibnamefont
  {Mierzejewski}},\ }\bibfield  {title} {\bibinfo {title} {{Coexistence of
  anomalous and normal diffusion in integrable {M}ott insulators}},\ }\href
  {https://doi.org/10.1103/PhysRevB.85.214409} {\bibfield  {journal} {\bibinfo
  {journal} {Phys. Rev. B}\ }\textbf {\bibinfo {volume} {85}},\ \bibinfo
  {pages} {214409} (\bibinfo {year} {2012})}\BibitemShut {NoStop}%
\bibitem [{\citenamefont {Karrasch}\ \emph {et~al.}(2014)\citenamefont
  {Karrasch}, \citenamefont {Moore},\ and\ \citenamefont
  {Heidrich-Meisner}}]{karrasch14}%
  \BibitemOpen
  \bibfield  {author} {\bibinfo {author} {\bibfnamefont {C.}~\bibnamefont
  {Karrasch}}, \bibinfo {author} {\bibfnamefont {J.~E.}\ \bibnamefont
  {Moore}},\ and\ \bibinfo {author} {\bibfnamefont {F.}~\bibnamefont
  {Heidrich-Meisner}},\ }\bibfield  {title} {\bibinfo {title} {{Real-time and
  real-space spin and energy dynamics in one-dimensional spin-1/2 systems
  induced by local quantum quenches at finite temperatures}},\ }\href
  {https://doi.org/10.1103/PhysRevB.89.075139} {\bibfield  {journal} {\bibinfo
  {journal} {Phys. Rev. B}\ }\textbf {\bibinfo {volume} {89}},\ \bibinfo
  {pages} {075139} (\bibinfo {year} {2014})}\BibitemShut {NoStop}%
\bibitem [{\citenamefont {Ilievski}\ \emph {et~al.}(2018)\citenamefont
  {Ilievski}, \citenamefont {De~Nardis}, \citenamefont {Medenjak},\ and\
  \citenamefont {Prosen}}]{ilievski18}%
  \BibitemOpen
  \bibfield  {author} {\bibinfo {author} {\bibfnamefont {E.}~\bibnamefont
  {Ilievski}}, \bibinfo {author} {\bibfnamefont {J.}~\bibnamefont {De~Nardis}},
  \bibinfo {author} {\bibfnamefont {M.}~\bibnamefont {Medenjak}},\ and\
  \bibinfo {author} {\bibfnamefont {T.}~\bibnamefont {Prosen}},\ }\bibfield
  {title} {\bibinfo {title} {{Superdiffusion in One-Dimensional Quantum Lattice
  Models}},\ }\href {https://doi.org/10.1103/PhysRevLett.121.230602} {\bibfield
   {journal} {\bibinfo  {journal} {Phys. Rev. Lett.}\ }\textbf {\bibinfo
  {volume} {121}},\ \bibinfo {pages} {230602} (\bibinfo {year}
  {2018})}\BibitemShut {NoStop}%
\bibitem [{\citenamefont {Medenjak}\ \emph {et~al.}(2017)\citenamefont
  {Medenjak}, \citenamefont {Karrasch},\ and\ \citenamefont
  {Prosen}}]{medenjak17}%
  \BibitemOpen
  \bibfield  {author} {\bibinfo {author} {\bibfnamefont {M.}~\bibnamefont
  {Medenjak}}, \bibinfo {author} {\bibfnamefont {C.}~\bibnamefont {Karrasch}},\
  and\ \bibinfo {author} {\bibfnamefont {T.}~\bibnamefont {Prosen}},\
  }\bibfield  {title} {\bibinfo {title} {{Lower Bounding Diffusion Constant by
  the Curvature of {D}rude Weight}},\ }\href
  {https://doi.org/10.1103/PhysRevLett.119.080602} {\bibfield  {journal}
  {\bibinfo  {journal} {Phys. Rev. Lett.}\ }\textbf {\bibinfo {volume} {119}},\
  \bibinfo {pages} {080602} (\bibinfo {year} {2017})}\BibitemShut {NoStop}%
\bibitem [{\citenamefont {Gopalakrishnan}\ and\ \citenamefont
  {Vasseur}(2019)}]{gopalakrishnan19}%
  \BibitemOpen
  \bibfield  {author} {\bibinfo {author} {\bibfnamefont {S.}~\bibnamefont
  {Gopalakrishnan}}\ and\ \bibinfo {author} {\bibfnamefont {R.}~\bibnamefont
  {Vasseur}},\ }\bibfield  {title} {\bibinfo {title} {{Kinetic Theory of Spin
  Diffusion and Superdiffusion in {XXZ} Spin Chains}},\ }\href
  {https://doi.org/10.1103/PhysRevLett.122.127202} {\bibfield  {journal}
  {\bibinfo  {journal} {Phys. Rev. Lett.}\ }\textbf {\bibinfo {volume} {122}},\
  \bibinfo {pages} {127202} (\bibinfo {year} {2019})}\BibitemShut {NoStop}%
\bibitem [{\citenamefont {Prelov\v{s}ek}\ \emph {et~al.}(2004)\citenamefont
  {Prelov\v{s}ek}, \citenamefont {Shawish}, \citenamefont {Zotos},\ and\
  \citenamefont {Long}}]{prelovsek04}%
  \BibitemOpen
  \bibfield  {author} {\bibinfo {author} {\bibfnamefont {P.}~\bibnamefont
  {Prelov\v{s}ek}}, \bibinfo {author} {\bibfnamefont {S.~E.}\ \bibnamefont
  {Shawish}}, \bibinfo {author} {\bibfnamefont {X.}~\bibnamefont {Zotos}},\
  and\ \bibinfo {author} {\bibfnamefont {M.}~\bibnamefont {Long}},\ }\bibfield
  {title} {\bibinfo {title} {{Anomalous scaling of conductivity in integrable
  fermion systems}},\ }\href {https://doi.org/10.1103/PhysRevB.70.205129}
  {\bibfield  {journal} {\bibinfo  {journal} {Phys. Rev. B}\ }\textbf {\bibinfo
  {volume} {70}},\ \bibinfo {pages} {205129} (\bibinfo {year}
  {2004})}\BibitemShut {NoStop}%
\bibitem [{\citenamefont {{\v{Z}}nidari{\v{c}}}(2014)}]{znidaric14}%
  \BibitemOpen
  \bibfield  {author} {\bibinfo {author} {\bibfnamefont {M.}~\bibnamefont
  {{\v{Z}}nidari{\v{c}}}},\ }\bibfield  {title} {\bibinfo {title} {{Anomalous
  nonequilibrium current fluctuations in the Heisenberg model}},\ }\href
  {https://doi.org/10.1103/PhysRevB.90.115156} {\bibfield  {journal} {\bibinfo
  {journal} {Phys. Rev. B}\ }\textbf {\bibinfo {volume} {90}},\ \bibinfo
  {pages} {115156} (\bibinfo {year} {2014})}\BibitemShut {NoStop}%
\bibitem [{\citenamefont {Prelov\v{s}ek}\ \emph {et~al.}(2022)\citenamefont
  {Prelov\v{s}ek}, \citenamefont {Nandy}, \citenamefont {Lenar\v{c}i\v{c}},
  \citenamefont {Mierzejewski},\ and\ \citenamefont {Herbrych}}]{prelovsek22}%
  \BibitemOpen
  \bibfield  {author} {\bibinfo {author} {\bibfnamefont {P.}~\bibnamefont
  {Prelov\v{s}ek}}, \bibinfo {author} {\bibfnamefont {S.}~\bibnamefont
  {Nandy}}, \bibinfo {author} {\bibfnamefont {Z.}~\bibnamefont
  {Lenar\v{c}i\v{c}}}, \bibinfo {author} {\bibfnamefont {M.}~\bibnamefont
  {Mierzejewski}},\ and\ \bibinfo {author} {\bibfnamefont {J.}~\bibnamefont
  {Herbrych}},\ }\bibfield  {title} {\bibinfo {title} {{From dissipationless to
  normal diffusion in the easy-axis {H}eisenberg spin chain}},\ }\href
  {https://doi.org/10.1103/PhysRevB.106.245104} {\bibfield  {journal} {\bibinfo
   {journal} {Phys. Rev. B}\ }\textbf {\bibinfo {volume} {106}},\ \bibinfo
  {pages} {245104} (\bibinfo {year} {2022})}\BibitemShut {NoStop}%
\bibitem [{\citenamefont {Paw\l{}owski}\ \emph {et~al.}(2025)\citenamefont
  {Paw\l{}owski}, \citenamefont {Mierzejewski},\ and\ \citenamefont
  {Prelov\v{s}ek}}]{pawlowski25}%
  \BibitemOpen
  \bibfield  {author} {\bibinfo {author} {\bibfnamefont {J.}~\bibnamefont
  {Paw\l{}owski}}, \bibinfo {author} {\bibfnamefont {M.}~\bibnamefont
  {Mierzejewski}},\ and\ \bibinfo {author} {\bibfnamefont {P.}~\bibnamefont
  {Prelov\v{s}ek}},\ }\bibfield  {title} {\bibinfo {title} {{Thouless approach
  in transport in integrable and perturbed easy-axis Heisenberg chains}},\
  }\href {https://doi.org/10.1103/PhysRevB.111.L201113} {\bibfield  {journal}
  {\bibinfo  {journal} {Phys. Rev. B}\ }\textbf {\bibinfo {volume} {111}},\
  \bibinfo {pages} {L201113} (\bibinfo {year} {2025})}\BibitemShut {NoStop}%
\bibitem [{\citenamefont {Ogata}\ and\ \citenamefont {Shiba}(1990)}]{ogata90}%
  \BibitemOpen
  \bibfield  {author} {\bibinfo {author} {\bibfnamefont {M.}~\bibnamefont
  {Ogata}}\ and\ \bibinfo {author} {\bibfnamefont {H.}~\bibnamefont {Shiba}},\
  }\bibfield  {title} {\bibinfo {title} {{Bethe-ansatz wave function, momentum
  distribution, and spin correlation in the one-dimensional strongly correlated
  {H}ubbard model}},\ }\href {https://doi.org/10.1103/PhysRevB.41.2326}
  {\bibfield  {journal} {\bibinfo  {journal} {Phys. Rev. B}\ }\textbf {\bibinfo
  {volume} {41}},\ \bibinfo {pages} {2326} (\bibinfo {year}
  {1990})}\BibitemShut {NoStop}%
\bibitem [{\citenamefont {Bertini}\ \emph {et~al.}(2017)\citenamefont
  {Bertini}, \citenamefont {Tartaglia},\ and\ \citenamefont
  {Calabrese}}]{bertini17}%
  \BibitemOpen
  \bibfield  {author} {\bibinfo {author} {\bibfnamefont {B.}~\bibnamefont
  {Bertini}}, \bibinfo {author} {\bibfnamefont {E.}~\bibnamefont {Tartaglia}},\
  and\ \bibinfo {author} {\bibfnamefont {P.}~\bibnamefont {Calabrese}},\
  }\bibfield  {title} {\bibinfo {title} {{Quantum quench in the infinitely
  repulsive {H}ubbard model: the stationary state}},\ }\href
  {https://doi.org/10.1088/1742-5468/aa8c2c} {\bibfield  {journal} {\bibinfo
  {journal} {J. Stat. Mech.}\ }\textbf {\bibinfo {volume} {2017}},\ \bibinfo
  {pages} {103107} (\bibinfo {year} {2017})}\BibitemShut {NoStop}%
\bibitem [{\citenamefont {Tartaglia}\ \emph {et~al.}()\citenamefont
  {Tartaglia}, \citenamefont {Calabrese},\ and\ \citenamefont
  {Bertini}}]{tartaglia22}%
  \BibitemOpen
  \bibfield  {author} {\bibinfo {author} {\bibfnamefont {E.}~\bibnamefont
  {Tartaglia}}, \bibinfo {author} {\bibfnamefont {P.}~\bibnamefont
  {Calabrese}},\ and\ \bibinfo {author} {\bibfnamefont {B.}~\bibnamefont
  {Bertini}},\ }\bibfield  {title} {\bibinfo {title} {{Real-time evolution in
  the Hubbard model with infinite repulsion}},\ }\href
  {https://doi.org/10.21468/SciPostPhys.12.1.028} {\bibfield  {journal}
  {\bibinfo  {journal} {SciPost Phys.}\ }\textbf {\bibinfo {volume} {12}},\
  \bibinfo {pages} {028}}\BibitemShut {NoStop}%
\bibitem [{\citenamefont {Feldmeier}\ \emph {et~al.}(2022)\citenamefont
  {Feldmeier}, \citenamefont {Witczak-Krempa},\ and\ \citenamefont
  {Knap}}]{feldmeier22}%
  \BibitemOpen
  \bibfield  {author} {\bibinfo {author} {\bibfnamefont {J.}~\bibnamefont
  {Feldmeier}}, \bibinfo {author} {\bibfnamefont {W.}~\bibnamefont
  {Witczak-Krempa}},\ and\ \bibinfo {author} {\bibfnamefont {M.}~\bibnamefont
  {Knap}},\ }\bibfield  {title} {\bibinfo {title} {{Emergent tracer dynamics in
  constrained quantum systems}},\ }\href
  {https://doi.org/10.1103/PhysRevB.106.094303} {\bibfield  {journal} {\bibinfo
   {journal} {Phys. Rev. B}\ }\textbf {\bibinfo {volume} {106}},\ \bibinfo
  {pages} {1} (\bibinfo {year} {2022})}\BibitemShut {NoStop}%
\bibitem [{\citenamefont {R\k{e}kas}\ \emph {et~al.}(2026)\citenamefont
  {R\k{e}kas}, \citenamefont {Mierzejewski}, \citenamefont {Lenar\v{c}i\v{c}},\
  and\ \citenamefont {Prelov\v{s}ek}}]{rekas26}%
  \BibitemOpen
  \bibfield  {author} {\bibinfo {author} {\bibfnamefont {J.}~\bibnamefont
  {R\k{e}kas}}, \bibinfo {author} {\bibfnamefont {M.}~\bibnamefont
  {Mierzejewski}}, \bibinfo {author} {\bibfnamefont {Z.}~\bibnamefont
  {Lenar\v{c}i\v{c}}},\ and\ \bibinfo {author} {\bibfnamefont {P.}~\bibnamefont
  {Prelov\v{s}ek}},\ }\bibfield  {title} {\bibinfo {title} {{Spin subdiffusion
  in perturbed infinite-$U$ Hubbard chain}},\ }\href
  {https://doi.org/10.1103/rxjt-nhxc} {\bibfield  {journal} {\bibinfo
  {journal} {Phys. Rev. B}\ }\textbf {\bibinfo {volume} {114}},\ \bibinfo
  {pages} {L171109} (\bibinfo {year} {2026})}\BibitemShut {NoStop}%
\bibitem [{\citenamefont {{De Nardis}}\ \emph {et~al.}(2022)\citenamefont {{De
  Nardis}}, \citenamefont {Gopalakrishnan}, \citenamefont {Vasseur},\ and\
  \citenamefont {Ware}}]{denardis22}%
  \BibitemOpen
  \bibfield  {author} {\bibinfo {author} {\bibfnamefont {J.}~\bibnamefont {{De
  Nardis}}}, \bibinfo {author} {\bibfnamefont {S.}~\bibnamefont
  {Gopalakrishnan}}, \bibinfo {author} {\bibfnamefont {R.}~\bibnamefont
  {Vasseur}},\ and\ \bibinfo {author} {\bibfnamefont {B.}~\bibnamefont
  {Ware}},\ }\bibfield  {title} {\bibinfo {title} {{Subdiffusive hydrodynamics
  of nearly integrable anisotropic spin chains}},\ }\href
  {https://doi.org/10.1073/pnas.2202823119} {\bibfield  {journal} {\bibinfo
  {journal} {Proc. Natl. Acad. Sci. U.S.A.}\ }\textbf {\bibinfo {volume}
  {119}},\ \bibinfo {pages} {1} (\bibinfo {year} {2022})}\BibitemShut {NoStop}%
\bibitem [{\citenamefont {Krajnik}\ \emph {et~al.}(2024)\citenamefont
  {Krajnik}, \citenamefont {Schmidt}, \citenamefont {Pasquier}, \citenamefont
  {Prosen},\ and\ \citenamefont {Ilievski}}]{krajnik24}%
  \BibitemOpen
  \bibfield  {author} {\bibinfo {author} {\bibfnamefont {{\v{Z}}.}~\bibnamefont
  {Krajnik}}, \bibinfo {author} {\bibfnamefont {J.}~\bibnamefont {Schmidt}},
  \bibinfo {author} {\bibfnamefont {V.}~\bibnamefont {Pasquier}}, \bibinfo
  {author} {\bibfnamefont {T.}~\bibnamefont {Prosen}},\ and\ \bibinfo {author}
  {\bibfnamefont {E.}~\bibnamefont {Ilievski}},\ }\bibfield  {title} {\bibinfo
  {title} {{Universal anomalous fluctuations in charged single-file systems}},\
  }\href {https://doi.org/10.1103/PhysRevResearch.6.013260} {\bibfield
  {journal} {\bibinfo  {journal} {Phys. Rev. Research}\ }\textbf {\bibinfo
  {volume} {6}},\ \bibinfo {pages} {013260} (\bibinfo {year}
  {2024})}\BibitemShut {NoStop}%
\bibitem [{\citenamefont {Sala}\ \emph {et~al.}(2020)\citenamefont {Sala},
  \citenamefont {Rakovszky}, \citenamefont {Verresen}, \citenamefont {Knap},\
  and\ \citenamefont {Pollmann}}]{sala20}%
  \BibitemOpen
  \bibfield  {author} {\bibinfo {author} {\bibfnamefont {P.}~\bibnamefont
  {Sala}}, \bibinfo {author} {\bibfnamefont {T.}~\bibnamefont {Rakovszky}},
  \bibinfo {author} {\bibfnamefont {R.}~\bibnamefont {Verresen}}, \bibinfo
  {author} {\bibfnamefont {M.}~\bibnamefont {Knap}},\ and\ \bibinfo {author}
  {\bibfnamefont {F.}~\bibnamefont {Pollmann}},\ }\bibfield  {title} {\bibinfo
  {title} {Ergodicity breaking arising from hilbert space fragmentation in
  dipole-conserving hamiltonians},\ }\href
  {https://doi.org/10.1103/PhysRevX.10.011047} {\bibfield  {journal} {\bibinfo
  {journal} {Phys. Rev. X}\ }\textbf {\bibinfo {volume} {10}},\ \bibinfo
  {pages} {011047} (\bibinfo {year} {2020})}\BibitemShut {NoStop}%
\bibitem [{\citenamefont {Khemani}\ \emph {et~al.}(2020)\citenamefont
  {Khemani}, \citenamefont {Hermele},\ and\ \citenamefont
  {Nandkishore}}]{khemani20}%
  \BibitemOpen
  \bibfield  {author} {\bibinfo {author} {\bibfnamefont {V.}~\bibnamefont
  {Khemani}}, \bibinfo {author} {\bibfnamefont {M.}~\bibnamefont {Hermele}},\
  and\ \bibinfo {author} {\bibfnamefont {R.}~\bibnamefont {Nandkishore}},\
  }\bibfield  {title} {\bibinfo {title} {Localization from hilbert space
  shattering: From theory to physical realizations},\ }\href
  {https://doi.org/10.1103/PhysRevB.101.174204} {\bibfield  {journal} {\bibinfo
   {journal} {Phys. Rev. B}\ }\textbf {\bibinfo {volume} {101}},\ \bibinfo
  {pages} {174204} (\bibinfo {year} {2020})}\BibitemShut {NoStop}%
\bibitem [{\citenamefont {Feldmeier}\ \emph {et~al.}(2020)\citenamefont
  {Feldmeier}, \citenamefont {Sala}, \citenamefont {De~Tomasi}, \citenamefont
  {Pollmann},\ and\ \citenamefont {Knap}}]{feldmeier20}%
  \BibitemOpen
  \bibfield  {author} {\bibinfo {author} {\bibfnamefont {J.}~\bibnamefont
  {Feldmeier}}, \bibinfo {author} {\bibfnamefont {P.}~\bibnamefont {Sala}},
  \bibinfo {author} {\bibfnamefont {G.}~\bibnamefont {De~Tomasi}}, \bibinfo
  {author} {\bibfnamefont {F.}~\bibnamefont {Pollmann}},\ and\ \bibinfo
  {author} {\bibfnamefont {M.}~\bibnamefont {Knap}},\ }\bibfield  {title}
  {\bibinfo {title} {{Anomalous Diffusion in Dipole- and
  Higher-Moment-Conserving Systems}},\ }\href
  {https://doi.org/10.1103/PhysRevLett.125.245303} {\bibfield  {journal}
  {\bibinfo  {journal} {Phys. Rev. Lett.}\ }\textbf {\bibinfo {volume} {125}},\
  \bibinfo {pages} {245303} (\bibinfo {year} {2020})}\BibitemShut {NoStop}%
\bibitem [{\citenamefont {Kohlert}\ \emph {et~al.}(2023)\citenamefont
  {Kohlert}, \citenamefont {Scherg}, \citenamefont {Sala}, \citenamefont
  {Pollmann}, \citenamefont {Hebbe~Madhusudhana}, \citenamefont {Bloch},\ and\
  \citenamefont {Aidelsburger}}]{kohlert23}%
  \BibitemOpen
  \bibfield  {author} {\bibinfo {author} {\bibfnamefont {T.}~\bibnamefont
  {Kohlert}}, \bibinfo {author} {\bibfnamefont {S.}~\bibnamefont {Scherg}},
  \bibinfo {author} {\bibfnamefont {P.}~\bibnamefont {Sala}}, \bibinfo {author}
  {\bibfnamefont {F.}~\bibnamefont {Pollmann}}, \bibinfo {author}
  {\bibfnamefont {B.}~\bibnamefont {Hebbe~Madhusudhana}}, \bibinfo {author}
  {\bibfnamefont {I.}~\bibnamefont {Bloch}},\ and\ \bibinfo {author}
  {\bibfnamefont {M.}~\bibnamefont {Aidelsburger}},\ }\bibfield  {title}
  {\bibinfo {title} {{Exploring the Regime of Fragmentation in Strongly Tilted
  Fermi-Hubbard Chains}},\ }\href
  {https://doi.org/10.1103/PhysRevLett.130.010201} {\bibfield  {journal}
  {\bibinfo  {journal} {Phys. Rev. Lett.}\ }\textbf {\bibinfo {volume} {130}},\
  \bibinfo {pages} {010201} (\bibinfo {year} {2023})}\BibitemShut {NoStop}%
\bibitem [{\citenamefont {Prelov\v{s}ek}\ \emph {et~al.}(2024)\citenamefont
  {Prelov\v{s}ek}, \citenamefont {Nandy},\ and\ \citenamefont
  {Mierzejewski}}]{prelovsek24}%
  \BibitemOpen
  \bibfield  {author} {\bibinfo {author} {\bibfnamefont {P.}~\bibnamefont
  {Prelov\v{s}ek}}, \bibinfo {author} {\bibfnamefont {S.}~\bibnamefont
  {Nandy}},\ and\ \bibinfo {author} {\bibfnamefont {M.}~\bibnamefont
  {Mierzejewski}},\ }\bibfield  {title} {\bibinfo {title} {{Einstein relation
  for subdiffusive relaxation in Stark chains}},\ }\href
  {https://doi.org/10.1103/PhysRevB.110.L081105} {\bibfield  {journal}
  {\bibinfo  {journal} {Phys. Rev. B}\ }\textbf {\bibinfo {volume} {110}},\
  \bibinfo {pages} {L081105} (\bibinfo {year} {2024})}\BibitemShut {NoStop}%
\bibitem [{\citenamefont {Gopalakrishnan}\ \emph {et~al.}(2016)\citenamefont
  {Gopalakrishnan}, \citenamefont {Agarwal}, \citenamefont {Demler},
  \citenamefont {Huse},\ and\ \citenamefont {Knap}}]{gopalakrishnan16}%
  \BibitemOpen
  \bibfield  {author} {\bibinfo {author} {\bibfnamefont {S.}~\bibnamefont
  {Gopalakrishnan}}, \bibinfo {author} {\bibfnamefont {K.}~\bibnamefont
  {Agarwal}}, \bibinfo {author} {\bibfnamefont {E.~A.}\ \bibnamefont {Demler}},
  \bibinfo {author} {\bibfnamefont {D.~A.}\ \bibnamefont {Huse}},\ and\
  \bibinfo {author} {\bibfnamefont {M.}~\bibnamefont {Knap}},\ }\bibfield
  {title} {\bibinfo {title} {{Griffiths effects and slow dynamics in nearly
  many-body localized systems}},\ }\href
  {https://doi.org/10.1103/PhysRevB.93.134206} {\bibfield  {journal} {\bibinfo
  {journal} {Phys. Rev. B}\ }\textbf {\bibinfo {volume} {93}},\ \bibinfo
  {pages} {134206} (\bibinfo {year} {2016})}\BibitemShut {NoStop}%
\bibitem [{\citenamefont {L{\"u}schen}\ \emph {et~al.}(2017)\citenamefont
  {L{\"u}schen}, \citenamefont {Bordia}, \citenamefont {Scherg}, \citenamefont
  {Alet}, \citenamefont {Altman}, \citenamefont {Schneider},\ and\
  \citenamefont {Bloch}}]{luschen17}%
  \BibitemOpen
  \bibfield  {author} {\bibinfo {author} {\bibfnamefont {H.~P.}\ \bibnamefont
  {L{\"u}schen}}, \bibinfo {author} {\bibfnamefont {P.}~\bibnamefont {Bordia}},
  \bibinfo {author} {\bibfnamefont {S.}~\bibnamefont {Scherg}}, \bibinfo
  {author} {\bibfnamefont {F.}~\bibnamefont {Alet}}, \bibinfo {author}
  {\bibfnamefont {E.}~\bibnamefont {Altman}}, \bibinfo {author} {\bibfnamefont
  {U.}~\bibnamefont {Schneider}},\ and\ \bibinfo {author} {\bibfnamefont
  {I.}~\bibnamefont {Bloch}},\ }\bibfield  {title} {\bibinfo {title}
  {{Observation of Slow Dynamics near the Many-Body Localization Transition in
  One-Dimensional Quasiperiodic Systems}},\ }\href
  {https://doi.org/10.1103/PhysRevLett.119.260401} {\bibfield  {journal}
  {\bibinfo  {journal} {Phys. Rev. Lett.}\ }\textbf {\bibinfo {volume} {119}},\
  \bibinfo {pages} {260401} (\bibinfo {year} {2017})}\BibitemShut {NoStop}%
\bibitem [{\citenamefont {Guardado-Sanchez}\ \emph {et~al.}(2020)\citenamefont
  {Guardado-Sanchez}, \citenamefont {Morningstar}, \citenamefont {Spar},
  \citenamefont {Brown}, \citenamefont {Huse},\ and\ \citenamefont
  {Bakr}}]{guardado20}%
  \BibitemOpen
  \bibfield  {author} {\bibinfo {author} {\bibfnamefont {E.}~\bibnamefont
  {Guardado-Sanchez}}, \bibinfo {author} {\bibfnamefont {A.}~\bibnamefont
  {Morningstar}}, \bibinfo {author} {\bibfnamefont {B.~M.}\ \bibnamefont
  {Spar}}, \bibinfo {author} {\bibfnamefont {P.~T.}\ \bibnamefont {Brown}},
  \bibinfo {author} {\bibfnamefont {D.~A.}\ \bibnamefont {Huse}},\ and\
  \bibinfo {author} {\bibfnamefont {W.~S.}\ \bibnamefont {Bakr}},\ }\bibfield
  {title} {\bibinfo {title} {{Subdiffusion and Heat Transport in a Tilted
  Two-Dimensional Fermi-Hubbard System}},\ }\href
  {https://doi.org/10.1103/PhysRevX.10.011042} {\bibfield  {journal} {\bibinfo
  {journal} {Phys. Rev. X}\ }\textbf {\bibinfo {volume} {10}},\ \bibinfo
  {pages} {011042} (\bibinfo {year} {2020})}\BibitemShut {NoStop}%
\bibitem [{\citenamefont {Zadnik}\ and\ \citenamefont
  {Fagotti}(2021)}]{zadnik21}%
  \BibitemOpen
  \bibfield  {author} {\bibinfo {author} {\bibfnamefont {L.}~\bibnamefont
  {Zadnik}}\ and\ \bibinfo {author} {\bibfnamefont {M.}~\bibnamefont
  {Fagotti}},\ }\bibfield  {title} {\bibinfo {title} {The folded spin-1/2 xxz
  model: I. diagonalisation, jamming, and ground state properties},\ }\href
  {https://doi.org/10.21468/SciPostPhysCore.4.2.010} {\bibfield  {journal}
  {\bibinfo  {journal} {SciPost Phys. Core}\ }\textbf {\bibinfo {volume} {4}},\
  \bibinfo {pages} {010} (\bibinfo {year} {2021})}\BibitemShut {NoStop}%
\bibitem [{\citenamefont {Zadnik}\ \emph {et~al.}(2021)\citenamefont {Zadnik},
  \citenamefont {Bidzhiev},\ and\ \citenamefont {Fagotti}}]{zadnik21a}%
  \BibitemOpen
  \bibfield  {author} {\bibinfo {author} {\bibfnamefont {L.}~\bibnamefont
  {Zadnik}}, \bibinfo {author} {\bibfnamefont {K.}~\bibnamefont {Bidzhiev}},\
  and\ \bibinfo {author} {\bibfnamefont {M.}~\bibnamefont {Fagotti}},\
  }\bibfield  {title} {\bibinfo {title} {{The folded spin-1/2 XXZ model: II.
  Thermodynamics and hydrodynamics with a minimal set of charges}},\ }\href
  {https://doi.org/10.21468/SCIPOSTPHYS.10.5.099} {\bibfield  {journal}
  {\bibinfo  {journal} {SciPost Phys.}\ }\textbf {\bibinfo {volume} {10}},\
  \bibinfo {pages} {1} (\bibinfo {year} {2021})}\BibitemShut {NoStop}%
\bibitem [{\citenamefont {Edwards}\ and\ \citenamefont
  {Thouless}(1972)}]{edwards72}%
  \BibitemOpen
  \bibfield  {author} {\bibinfo {author} {\bibfnamefont {J.~T.}\ \bibnamefont
  {Edwards}}\ and\ \bibinfo {author} {\bibfnamefont {D.~J.}\ \bibnamefont
  {Thouless}},\ }\bibfield  {title} {\bibinfo {title} {{Numerical studies of
  localization in disordered systems}},\ }\href
  {https://doi.org/10.1088/0022-3719/5/8/007} {\bibfield  {journal} {\bibinfo
  {journal} {J. Phys. C: Solid State Phys.}\ }\textbf {\bibinfo {volume} {5}},\
  \bibinfo {pages} {807} (\bibinfo {year} {1972})}\BibitemShut {NoStop}%
\bibitem [{\citenamefont {Long}\ \emph {et~al.}(2003)\citenamefont {Long},
  \citenamefont {Prelov\v{s}ek}, \citenamefont {El~Shawish}, \citenamefont
  {Karadamoglou},\ and\ \citenamefont {Zotos}}]{long03}%
  \BibitemOpen
  \bibfield  {author} {\bibinfo {author} {\bibfnamefont {M.~W.}\ \bibnamefont
  {Long}}, \bibinfo {author} {\bibfnamefont {P.}~\bibnamefont {Prelov\v{s}ek}},
  \bibinfo {author} {\bibfnamefont {S.}~\bibnamefont {El~Shawish}}, \bibinfo
  {author} {\bibfnamefont {J.}~\bibnamefont {Karadamoglou}},\ and\ \bibinfo
  {author} {\bibfnamefont {X.}~\bibnamefont {Zotos}},\ }\bibfield  {title}
  {\bibinfo {title} {{Finite-temperature dynamical correlations using the
  microcanonical ensemble and the {L}anczos algorithm}},\ }\href
  {https://doi.org/10.1103/PhysRevB.68.235106} {\bibfield  {journal} {\bibinfo
  {journal} {Phys. Rev. B}\ }\textbf {\bibinfo {volume} {68}},\ \bibinfo
  {pages} {235106} (\bibinfo {year} {2003})}\BibitemShut {NoStop}%
\bibitem [{\citenamefont {Prelov\v{s}ek}\ and\ \citenamefont
  {Bon\v{c}a}(2013)}]{prelovsek13}%
  \BibitemOpen
  \bibfield  {author} {\bibinfo {author} {\bibfnamefont {P.}~\bibnamefont
  {Prelov\v{s}ek}}\ and\ \bibinfo {author} {\bibfnamefont {J.}~\bibnamefont
  {Bon\v{c}a}},\ }\bibinfo {title} {{Ground State and Finite Temperature
  Lanczos Methods}},\ in\ \href {https://doi.org/10.1007/978-3-642-35106-8}
  {\emph {\bibinfo {booktitle} {Strongly Correlated Systems - Numerical
  Methods}}},\ \bibinfo {editor} {edited by\ \bibinfo {editor} {\bibfnamefont
  {A.}~\bibnamefont {Avella}}\ and\ \bibinfo {editor} {\bibfnamefont
  {F.}~\bibnamefont {Mancini}}}\ (\bibinfo  {publisher} {Springer, Berlin},\
  \bibinfo {year} {2013})\BibitemShut {NoStop}%
\bibitem [{\citenamefont {Prelov\v{s}ek}\ \emph {et~al.}(2021)\citenamefont
  {Prelov\v{s}ek}, \citenamefont {Mierzejewski},\ and\ \citenamefont
  {Herbrych}}]{prelovsek21}%
  \BibitemOpen
  \bibfield  {author} {\bibinfo {author} {\bibfnamefont {P.}~\bibnamefont
  {Prelov\v{s}ek}}, \bibinfo {author} {\bibfnamefont {M.}~\bibnamefont
  {Mierzejewski}},\ and\ \bibinfo {author} {\bibfnamefont {J.}~\bibnamefont
  {Herbrych}},\ }\bibfield  {title} {\bibinfo {title} {{Coexistence of
  diffusive and ballistic transport in integrable quantum lattice models}},\
  }\href {https://doi.org/10.1103/PhysRevB.104.115163} {\bibfield  {journal}
  {\bibinfo  {journal} {Phys. Rev. B}\ }\textbf {\bibinfo {volume} {104}},\
  \bibinfo {pages} {115163} (\bibinfo {year} {2021})}\BibitemShut {NoStop}%
\bibitem [{\citenamefont {Mori}(1965)}]{mori65}%
  \BibitemOpen
  \bibfield  {author} {\bibinfo {author} {\bibfnamefont {H.}~\bibnamefont
  {Mori}},\ }\bibfield  {title} {\bibinfo {title} {{Transport, collective
  motion, and Brownian motion}},\ }\href {https://doi.org/10.1143/PTP.33.423}
  {\bibfield  {journal} {\bibinfo  {journal} {Prog. Theor. Phys.}\ }\textbf
  {\bibinfo {volume} {33}},\ \bibinfo {pages} {423} (\bibinfo {year}
  {1965})}\BibitemShut {NoStop}%
\bibitem [{\citenamefont {Forster}(1975)}]{forster75}%
  \BibitemOpen
  \bibfield  {author} {\bibinfo {author} {\bibfnamefont {D.}~\bibnamefont
  {Forster}},\ }\href {https://doi.org/10.1002/zamm.19760560918} {\emph
  {\bibinfo {title} {Hydrodynamic Fluctuations, Broken Symmetry and Correlation
  Functions}}}\ (\bibinfo  {publisher} {CRC Press},\ \bibinfo {year}
  {1975})\BibitemShut {NoStop}%
\bibitem [{\citenamefont {Dagotto}(1994)}]{dagotto94}%
  \BibitemOpen
  \bibfield  {author} {\bibinfo {author} {\bibfnamefont {E.}~\bibnamefont
  {Dagotto}},\ }\bibfield  {title} {\bibinfo {title} {{Correlated electrons in
  high-temperature superconductors}},\ }\href
  {https://doi.org/10.1103/RevModPhys.66.763} {\bibfield  {journal} {\bibinfo
  {journal} {Rev. Mod. Phys.}\ }\textbf {\bibinfo {volume} {66}},\ \bibinfo
  {pages} {763} (\bibinfo {year} {1994})}\BibitemShut {NoStop}%
\bibitem [{\citenamefont {Bordia}\ \emph {et~al.}(2016)\citenamefont {Bordia},
  \citenamefont {L\"uschen}, \citenamefont {Hodgman}, \citenamefont
  {Schreiber}, \citenamefont {Bloch},\ and\ \citenamefont
  {Schneider}}]{bordia16}%
  \BibitemOpen
  \bibfield  {author} {\bibinfo {author} {\bibfnamefont {P.}~\bibnamefont
  {Bordia}}, \bibinfo {author} {\bibfnamefont {H.~P.}\ \bibnamefont
  {L\"uschen}}, \bibinfo {author} {\bibfnamefont {S.~S.}\ \bibnamefont
  {Hodgman}}, \bibinfo {author} {\bibfnamefont {M.}~\bibnamefont {Schreiber}},
  \bibinfo {author} {\bibfnamefont {I.}~\bibnamefont {Bloch}},\ and\ \bibinfo
  {author} {\bibfnamefont {U.}~\bibnamefont {Schneider}},\ }\bibfield  {title}
  {\bibinfo {title} {{Coupling Identical one-dimensional Many-Body Localized
  Systems}},\ }\href {https://doi.org/10.1103/PhysRevLett.116.140401}
  {\bibfield  {journal} {\bibinfo  {journal} {Phys. Rev. Lett.}\ }\textbf
  {\bibinfo {volume} {116}},\ \bibinfo {pages} {140401} (\bibinfo {year}
  {2016})}\BibitemShut {NoStop}%
\bibitem [{\citenamefont {Lieb}\ and\ \citenamefont {Wu}(1968)}]{lieb68}%
  \BibitemOpen
  \bibfield  {author} {\bibinfo {author} {\bibfnamefont {E.~H.}\ \bibnamefont
  {Lieb}}\ and\ \bibinfo {author} {\bibfnamefont {F.~Y.}\ \bibnamefont {Wu}},\
  }\bibfield  {title} {\bibinfo {title} {{Absence of Mott Transition in an
  Exact Solution of the Short-Range, One-Band Model in One Dimension}},\ }\href
  {https://doi.org/10.1103/PhysRevLett.20.1445} {\bibfield  {journal} {\bibinfo
   {journal} {Phys. Rev. Lett.}\ }\textbf {\bibinfo {volume} {20}},\ \bibinfo
  {pages} {1445} (\bibinfo {year} {1968})}\BibitemShut {NoStop}%
\bibitem [{\citenamefont {Gamayun}\ \emph {et~al.}(2023)\citenamefont
  {Gamayun}, \citenamefont {Hutsalyuk}, \citenamefont {Pozsgay},\ and\
  \citenamefont {Zvonarev}}]{gamayun23}%
  \BibitemOpen
  \bibfield  {author} {\bibinfo {author} {\bibfnamefont {O.}~\bibnamefont
  {Gamayun}}, \bibinfo {author} {\bibfnamefont {A.}~\bibnamefont {Hutsalyuk}},
  \bibinfo {author} {\bibfnamefont {B.}~\bibnamefont {Pozsgay}},\ and\ \bibinfo
  {author} {\bibfnamefont {M.~B.}\ \bibnamefont {Zvonarev}},\ }\bibfield
  {title} {\bibinfo {title} {{Finite temperature spin diffusion in the Hubbard
  model in the strong coupling limit}},\ }\href
  {https://doi.org/10.21468/SciPostPhys.15.2.073} {\bibfield  {journal}
  {\bibinfo  {journal} {SciPost Phys.}\ }\textbf {\bibinfo {volume} {15}},\
  \bibinfo {pages} {1} (\bibinfo {year} {2023})}\BibitemShut {NoStop}%
\end{thebibliography}%

\end{document}